\documentclass[
preprint,
 superscriptaddress,
 amsmath,amssymb,
aps,
]{revtex4-1}

\usepackage{graphicx}
\usepackage{dcolumn}
\usepackage{bm}
\usepackage{xcolor}
\usepackage{tabularray}

\begin{document}

\title{Cluster Effective Medium Theory for Concentrated Electrolytes:\\ From Molecular Associations to Macroscopic Properties}

\author{Daniel M. Markiewitz}
\affiliation{Department of Chemical Engineering, Massachusetts Institute of Technology, Cambridge, Massachusetts  02139, USA}

\author{Dhyllan A. Skiba}
\affiliation{Department of Mechanical Engineering, Massachusetts Institute of Technology, Cambridge, Massachusetts  02139, USA}

\author{Betar M. Gallant}
\affiliation{Department of Mechanical Engineering, Massachusetts Institute of Technology, Cambridge, Massachusetts  02139, USA}

\author{Martin Z. Bazant}
\email{e-mail: bazant@mit.edu}
\affiliation{Department of Chemical Engineering, Massachusetts Institute of Technology, Cambridge, Massachusetts  02139, USA}
\affiliation{Department of Mathematics, Massachusetts Institute of Technology, Cambridge, Massachusetts 02139, USA}

\date{\today}

\begin{abstract}
Understanding how molecular-level interactions give rise to macroscopic properties remains an open and challenging problem for the rational design of concentrated electrolytes and ionic liquids. Here, we propose a general Cluster Effective Medium (CEM) theory to predict the coarse-grained bulk electrolyte properties from the statistical mechanics of short-range ion-ion and ion-solvent associations. Having captured short-range correlations in the cluster distributions, we apply classical effective-medium theories to predict bulk properties from the estimated volume fraction and independent property contribution of each type of cluster. Even for very complex local environments, when given the limiting values for dilute and super-concentrated solutions CEM theory can predict the composition-dependence of diverse macroscopic properties, such as the ionic diffusivities, dielectric permittivity, electrical conductivity, and thermal conductivity. The theoretical predictions are in quantitative agreement with the dielectric permittivity and diffusivity of LiTFSI water-in-salt electrolytes over the full range of concentrations.

\end{abstract}

\maketitle

\section{Introduction}
Recently, there has been growing attention on novel electrolyte formulations such as Water-in-Salt Electrolytes (WiSEs), Salt-in-Ionic Liquids (SiILs), High Entropy Electrolytes (HEEs), and Localized High-Concentration Electrolytes (LHCEs) for energy storage systems and electrochemical materials processing~\cite{Suo2015,lewandowski2009ionic,yang2023all,efaw2023localized}. Compared to conventional battery electrolytes, these novel electrolytes exist at higher concentrations, tend to exhibit larger electrochemical stability windows, and enable higher charge density storage. At higher concentrations there exists significantly more ion pairing than conventional battery electrolytes; this feature indicates the importance of these microscopic structures to fundamental electrolyte properties.

Understanding and predicting the macroscopic properties of concentrated electrolytes and ionic liquids has remained a long-standing unsolved puzzle in chemical physics. Prior attempts, such as mean-field theories of ion transport~\cite{debye1923theory,onsager1927report,Onsager_Fuoss_1932,pitts1953extension,bernard1992conductance} and dielectric properties~\cite{garnett1904xii,Onsager_1936}, have been limited to dilute solutions dominated by long-range electrostatic interactions with little influence from short-range interactions. However in these concentrated electrolytes and ionic liquids, one observes that short-range interactions are dominant~\cite{levy2019spin}. These very strong short-range electrostatic interactions give rise to an equilibrium distribution of ion-solvent and ion-ion associations, i.e. molecular clusters~\cite{mceldrew2021ion}. This unresolved gap has wide-reaching implications since most electrolytes arising in electrochemical and biological systems are concentrated beyond the reach of classical theories~\cite{lo2012hofmeister,zheng2017research,borodin2020uncharted} prompting reliance on empirical correlations rather than predictive theory.

\begin{figure}[htb]
     \centering
     \includegraphics[width= .75\textwidth]{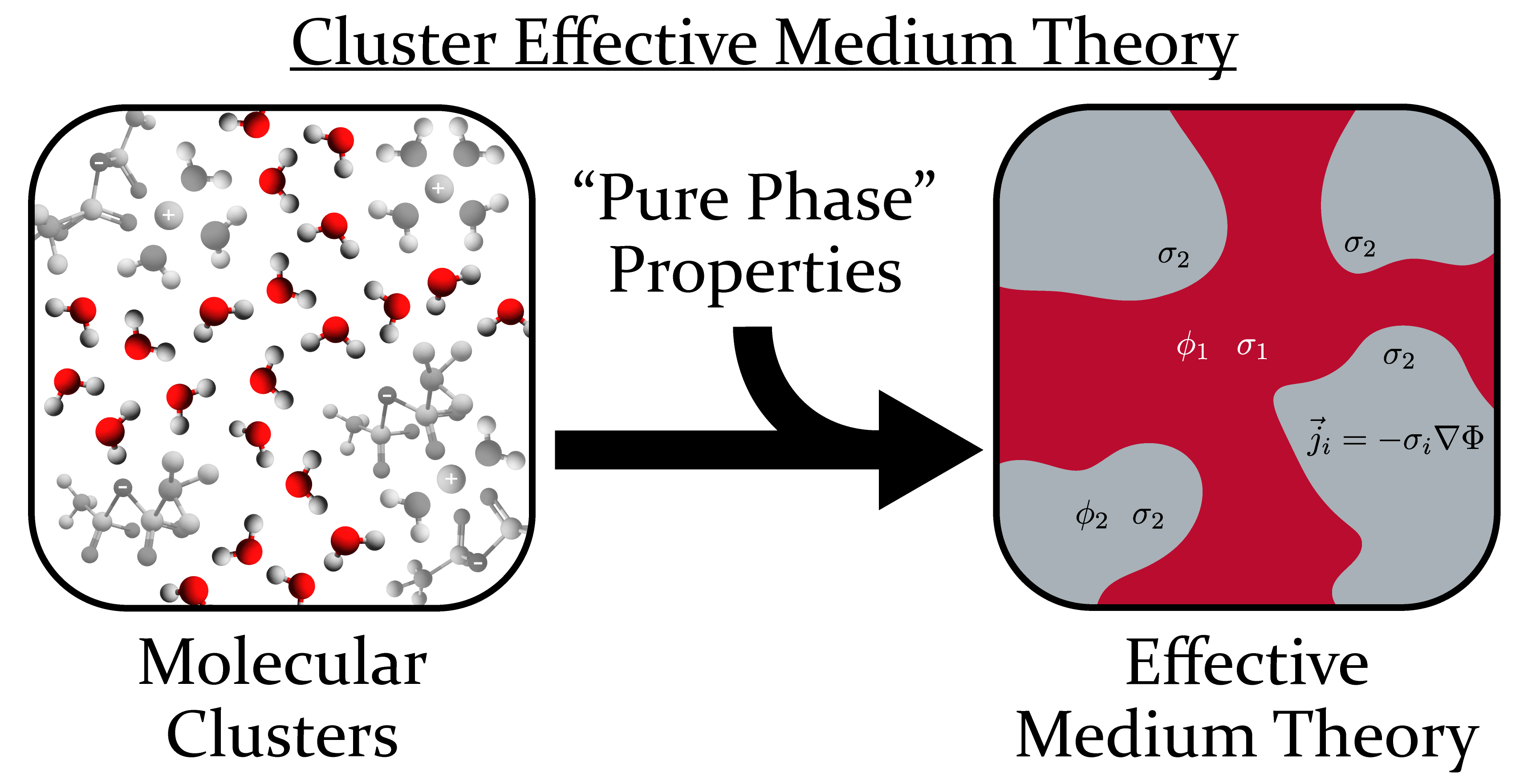}
     \caption{Cluster effective medium (CEM) theory is formed from: (1) Defining molecular domains that can be done with mean-field associating site thermodynamics (MFAST) theory creating a MFAST-CEM framework, (2) Assigning a characteristic property to each domain, (3) Averaging over the domains using mixing rules from effective medium theory.}
     \label{fig:Schematic}
\end{figure}

In this letter, we develop a general theory of macroscopic properties in concentrated solutions that accounts for molecular-level interactions that lead to microscopic and macroscopic structuring. We show that local solvation environments can determine (1) the modalities that contribute to the macroscopic properties as well as (2) the relevant domains for effective properties as depicted in Figure~\ref{fig:Schematic}. By leveraging existing effective medium theories, we complete the connections between microscopic modalities, electrolyte domains, and macroscopic electrolyte properties. Here, we focus our application and validations to quantitatively predict the dielectric permittivity and diffusivity in concentrated electrolytes with experimental parameterization. Since the theory is designed around accounting for short-range associations and clustering, it might be amenable to tackling similar issues that arise in other fields such as: polymer solutions and melts, nanoemulsions, colloidal aggregation/gelation, biomolecular condensates, and setting of cement paste. In the companion paper~\cite{Compan_PRE}, we derive the theory in greater detail than how it was initially introduced in Ref.~\cite{Experimental}.

\section{Theory}
We propose the cluster effective medium (CEM) theory motivated by both microscopic and macroscopic physics can capture macroscopic properties such as diffusivity, electrical conductivity, thermal conductivity, dielectric permittivity, magnetic permeability to name a few. Fundamentally, this theory extends mixing rules to these concentrated solutions and can be written analogously to macroscopic effective medium theories:  
\begin{equation}
    \label{Unified}
    \sigma^{eff} = f\left(\{\phi_i\},\{\sigma_i\}\right)
\end{equation}

\noindent Here, $\sigma^{eff}$ is the effective macroscopic property, e.g. electrical conductivity, $\{\phi_i\}$ is the set of the domains' volume fractions, $\{\sigma_i\}$ is the corresponding set of properties in the domains, and $f\left(\{\phi_i\},\{\sigma_i\}\right)$ is the mixing rule used to average the domains properties. Unlike typical macroscopic effective medium theories, we posit the domains can be classified based on the molecular microstates, e.g. the local solvation environments. 
\begin{equation}
    \label{g_phi}
    \phi_i = g\left(\{\varphi_j\},\{\theta_j\}\right)
\end{equation}

\noindent Here, $\{\varphi_j\}$ represents the set of species volume fractions, $\{\theta_j\}$ is the set of molecular microstates present, and $g\left(\{\varphi_j\},\{\theta_j\}\right)$ maps the individual domains volume fractions. In some cases, this mapping can be as simple as $\phi_i = \varphi_i$ or more complex depending on the microstates. Essentially, CEM theory seeks to capture the compositional variation in properties from the molecular heterogeneity. However to quantitatively capture the properties, the domain properties must pin the magnitude of these variations. These parameters can be obtained directly from experimental measurements or fitted to a specific model. 

\subsection{Cluster “Pure Phase” Properties}

Consider a solution with an equilibrium distribution of molecular cluster or nanoscale domains. These clusters could be comprised of ions, polymers, colloidal aggregates, etc. depending on the solution. Now one can assert that each type of cluster occupies a given volume fraction with a particular “pure phase” physical property, such as: dielectric permittivity, diffusivity, electrical conductivity, thermal conductivity, and magnetic permeability. This property is any that can be a coefficient in a “gradient-driven flux law” from a “potential-like variable" that approximately satisfies both Laplace’s equation in each cluster's domain and flux conservation at each interface between cluster domains. From this assumption and proper parameterization, we can adapt classical effective medium theories and rigorous bounds to determine conductivity-like properties~\cite{wiener_abhandlungen_1912,bruggeman1935berechnung,hashin_variational_1962,hashin_variational_1962-1,torquato2002random}, i.e. $f\left(\{\phi_i\},\{\sigma_i\}\right)$. The parameterization of these “pure phases” is essential. In this work, the domains are parameterized by experimental measurements. In the future, the theory could incorporate other theories that propose a microscopic mechanistic picture of the local dynamic responses. 

Obtaining the equilibrium distributions of molecular clusters can be done through various techniques theoretically~\cite{muller2001molecular,mceldrew2020theory}, computationally~\cite{seo2012electrolyte,mceldrew2021ion,efaw2023localized,stevenson2026evidence}, or experimentally~\cite{ebata1998vibrational,seo2012electrolyte,borodin2017liquid,efaw2023localized,lai2025linking,stevenson2026evidence}. For example, one can obtain the probability distribution of the microstates and the volume fractions using a statistical mechanical theory from pair-wise association free energies. Alternatively, one could directly extract these values from molecular dynamics simulations or advanced imaging experiments. Through these techniques, one obtains the probability distribution of the microstates, $\{\theta_i\}$, and the species volume fractions, $\{\varphi_i\}$, needed to use cluster effective medium theory. The probability distribution of the $i^{th}$ species' microstates can be considered as $\mathcal{P}_i(k)$ where $k$ indexes the microstate. Lastly, one would also need the “pure phase” physical property such as the pure solvent dielectric permittivity, which can be obtained via experiments or simulations.

{\it Dielectric Permittivity of Concentrated Electrolytes --}
Classically, the polarizability of a solution is thought to be governed by the response of the dipoles, quadrupoles, etc. to the electric field. Additionally, the electric field  can induce a dipole in charged and neutral species by displacing their electron clouds that also contributes to the solution's polarizability. In concentrated electrolytes, ion pairing will be non-negligible. Therefore, the free solvent, i.e. free Langevin dipoles, and the hydrated ionic clusters, i.e. mixed multipoles and induced dipoles, should contribute to the observed dielectric permittivity. The different multi-ion clusters will display varying multipole moments; thus for simplicity, they can be treated as an average property. Therefore from the local statistical perspective, we have two regions for the effective medium theory: (1) a highly polarizable free solvent region, $\varphi_s\mathcal{P}_s(0)$, with pure solvent dielectric permittivity ($\epsilon_r^\circ$) and (2) a weakly polarizable ionic region, $1-\varphi_s\mathcal{P}_s(0)$, with concentrated solution dielectric permittivity ($\epsilon_r^\bullet$). 

Therefore by using CEM theory, one can directly construct the molecular analogs of continuum effective medium theories to determine the effective dielectric constant:
\begin{equation}
    \label{Die_eff}
    \epsilon^{eff}_r = f\left(\varphi_s\mathcal{P}_s(0),1-\varphi_s\mathcal{P}_s(0),\epsilon_r^\circ,\epsilon_r^\bullet\right) 
\end{equation}

\noindent where $\epsilon^{eff}_r$ is the predicted measurable dielectric permittivity, $f\left(\{\phi_i\},\{\epsilon_{r,i}\}\right)$ is the mixing rule from effective medium theory, $\varphi_s$ is the volume fraction of solvent, and $\mathcal{P}_s(0)$ is the likelihood of the solvent to be free, i.e. a species with no ionic associations. The effective medium model employed should be chosen to align with the expected solution environment. For example in an isotropic solution with connected highly polarizable domains and isolated poorly polarizing inclusions, the Hashin \& Shtrikman upper bound approach would be reasonable to apply~\cite{hashin_variational_1962,hashin_variational_1962-1}. Furthermore, one can propose additional cluster-based regions to further resolve the measurable dielectric permittivity in the solution. Note, uniquely identifying the corresponding “pure phase” characteristic properties would require additional characterization of the solution.

\subsection{Collective Microstate Properties}

A direct requirement of CEM theory means having to work with clusters that can depend on the local solvation environment and not solely the species. For example when applying CEM theory to calculate the molecular diffusivity, the theory will produce individual clusters' effective diffusivities and not the species' diffusivity. It could be possible to probe these microstate diffusivity with molecular dynamics simulations or advanced experiments methods. However through careful accounting, one can connect the species' microstate diffusivity to its species' diffusivity.

Consider a solution with labeled clusters, the different kinds of clusters can diffuse with their own characteristic rate. The likelihood of a cluster existing can be obtained through the equilibrium distribution of these molecular clusters. To determine the species' diffusivity, one must take the weighted average of the species' cluster diffusivity where the weight is how likely the species will be in said cluster. In short, a species' diffusivity is its microstate diffusivity weighted by the likelihood of being in said microstate. Overall, properties that are specific to an individual cluster may be connected to species properties through careful analysis.

{\it Molecular Diffusivity of Concentrated Electrolytes --}
As previously discussed, the concentrated nature of these electrolytes leads to significant ion-pairing. Thereby, diffusion must account for different clusters' diffusivities contributing to a species' motion. Diffusive motion can be thought of as vehicular motion (e.g. ballistic collisions) and structural motion (e.g. molecular jumping) as they should both contribute to the observed diffusivity. Here we will propose one potential mechanism governing the microstate diffusivities; however other formulations could provide equivalent predictions. This idea is discussed in detail in the companion paper~\cite{Compan_PRE}. The ion pairs and clusters are expected to have a lower mobility than the free ions, i.e. ions without any ionic associations. Therefore, one can naively neglect the clustered ions' diffusivity contributions to the vehicular diffusivity and consider solely the free ions' contributions. The structural ionic diffusivity can be viewed as the breakup of ionic clusters and hopping to a new location. In the more concentrated regimes, one may expect the structural diffusivity to contribute significantly. Even though the clusters are expected to have lower mobilities, their structure remains dynamic as constituent species break apart and reform with other clusters due to thermal fluctuations. From this perspective, ions with only one ionic association can easily break their association to hop to another cluster. This leading-order contribution is consistent with naively treating the ionic clusters as immobile. 

Following CEM theory, the different microstate diffusivities must be weighted by the fraction of the species in said microstate.
\begin{equation}
    \label{D_eff}
    \mathcal{D}^{eff}_i = \langle\bar{D}_i \rangle = \sum_{j\in\{\theta_k\}} \bar{D}_{i|j}\mathcal{P}_i(j)
\end{equation}

\noindent where $\mathcal{D}^{eff}_i$ is the predicted measurable diffusivity, $\bar{D}_{i|j}=f_{i|j}\left(\{\phi_k\},\{D_{k}\}\right)$ is the effective diffusivity of species $i$ in its $j^{th}$ microstate, and $\mathcal{P}_i(j)$ is the likelihood of species $i$ to be in its $j^{th}$ microstate. 

Explicitly in the naive treatment, the dominant contributions to the diffusion will be from: the free microstates, $\mathcal{P}_i(0)$, undergoing vehicular diffusivity and the microstates with one ionic association, $\mathcal{P}_i(1)$, undergoing structural diffusivity, $\mathcal{D}^{eff}_i = \bar{D}_{i|0} \mathcal{P}_i(0) + \bar{D}_{i|1} \mathcal{P}_i(1)$. The effective vehicular and structural diffusivity can be determined through the application of an effective medium theory that aligns with the underlying solution structure. For example in an isotropic solution with connected highly conductive domains and isolated poorly conducting inclusions, the Hashin \& Shtrikman upper bound approach would be reasonable to use for determining the effective vehicular diffusivity~\cite{hashin_variational_1962,hashin_variational_1962-1}. Of course, additional effective diffusivities for other microstates could be added to further enhance the resolution.

\section{Results}
Let us apply our cluster effective medium theory to the dielectric permittivity and molecular diffusivities for the model concentrated electrolyte Water-in-LiTFSI (lithium bis(trifluoromethanesulfonyl)imide) over a wide range of concentrations. To obtain the equilibrium distribution of molecular clusters, we will employ our mean-field associating site thermodynamics (MFAST) theory that is shown briefly in the SI~\cite{SI} and detailed thoroughly in the companion paper~\cite{Compan_PRE}. Here, the Gibbs free energy of cation association is parameterized by molecular dynamic simulations~\cite{mceldrew2021ion}. Our MFAST theory allows a similar analysis to be conducted for solutions with multiple salts and solvents that can form multiple associations. These MFAST-CEM predictions use parameters from select experimental measurements taken at both the dilute and super-concentrated regimes and, then, are tested against prior experimental measurements over the entire concentration range~\cite{li2019transport,kim2021dynamic}. The companion paper covers a detailed discussion of CEM theory's experimental parameterization~\cite{Compan_PRE}.

\subsection{Dielectric Permittivity}

The formation of water rich domains have been observed in Water-in-LiTFSI~\cite{borodin2017liquid}. Therefore, these channels are expected to contain more free water and be more polarizable than the regions of enriched ionic clusters. From this perspective, Water-in-LiTFSI should display connected highly polarizable regions with dispersed weakly polarizable regions in an isotropic solution. This perspective aligns with the Hashin \& Shtrikman upper bound (H-S) and Bruggeman (B) effective medium theories ~\cite{hashin_variational_1962,hashin_variational_1962-1,bruggeman1935berechnung}. In this case, the CEM variants of the Hashin \& Shtrikman upper bound and Bruggeman approaches would be expressed as:
\begin{equation}
    \label{V_DE}
    \epsilon_r^{eff} = \begin{cases} 
      \left(\frac{\phi_{s|free}}{3\epsilon_r^\circ}+\frac{1-\phi_{s|free}}{2\epsilon_r^\circ+\epsilon_r^\bullet}\right)^{-1}-2\epsilon_r^\circ&, \text{ H-S} \\
      \epsilon_r^\bullet+\left(\epsilon_r^\circ-\epsilon_r^\bullet\right)\left(\frac{\epsilon_r^{eff}}{\epsilon_r^\circ}\right)^{1/3}\phi_{s|free}&, \text{ B} \\
   \end{cases}
\end{equation}

\noindent where $\phi_{s|free}=\varphi_s\mathcal{P}_s(0)$ is the volume fraction of free solvent.

\begin{figure}[h!]
     \centering
     \includegraphics[width= 0.7\textwidth]{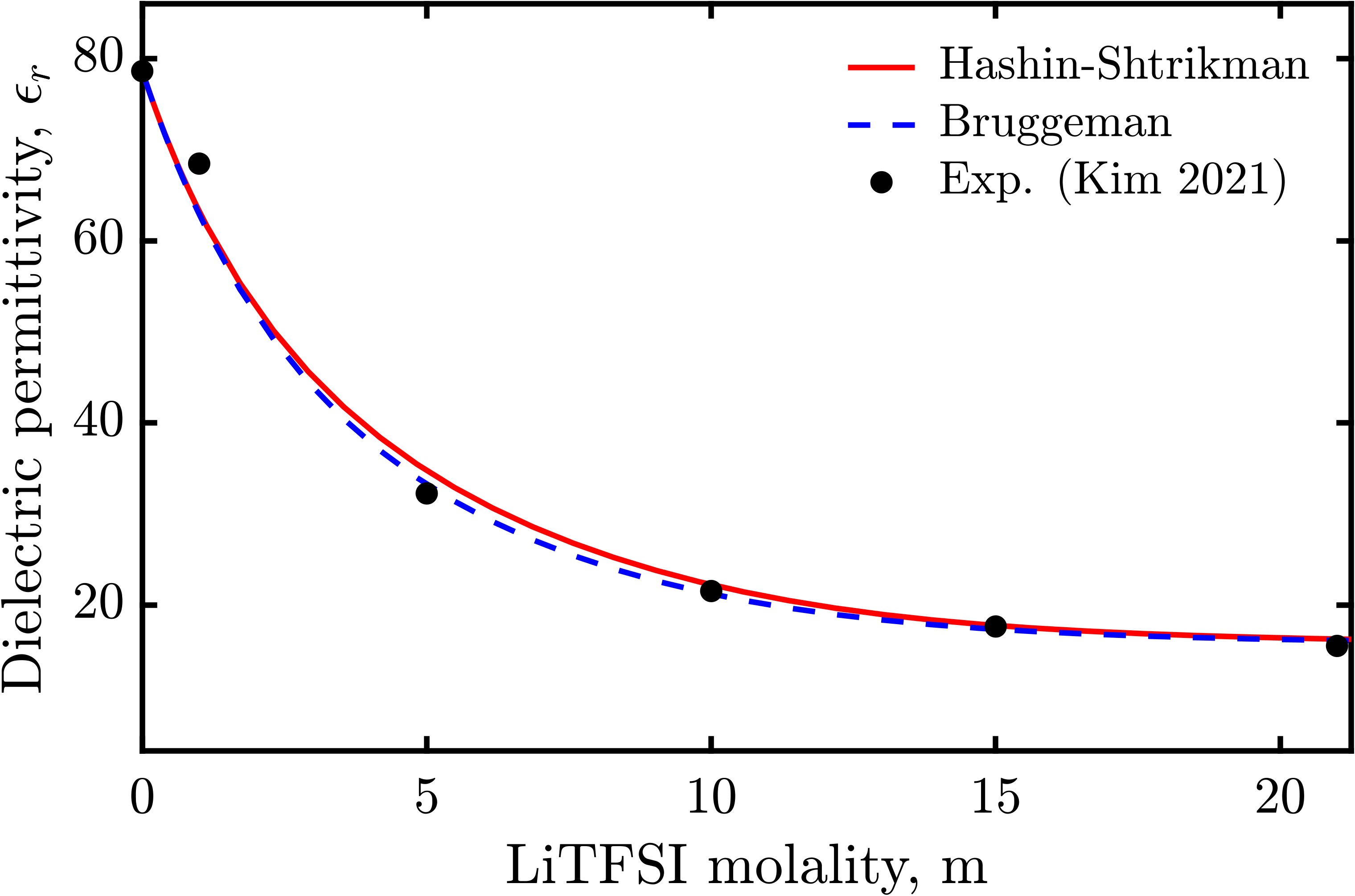}
     \caption{Dielectric permittivity in Water-in-LiTFSI. Our mean-field associating site thermodynamics with cluster effective medium framework predicts the relative dielectric permittivity using the Hashin \& Shtrikman upper bound and Bruggeman approaches compared against experimental measurements~\cite{kim2021dynamic}. The framework is applied at 25$^\circ$C in line with the experimental measurements and parameterized as follows: $\epsilon_r^\circ=78.6$ and $\epsilon_r^\bullet=15.54$ from \cite{kim2021dynamic}; $f_+=4$, $f_-=3$, $f_s=1$, and $\Delta g_+ = 6.46$ kJ/mol from \cite{mceldrew2021ion}; with molecular volumes $v_s$ = 20.18 \AA$^3$, $v_-$ = 162.81 \AA$^3$ using MoloVol~\cite{maglic2022molovol} and the ionic radius $v_+$ = 1.84 \AA$^3$.}
     \label{fig:DIE}
\end{figure}

The MFAST-CEM predictions for the dielectric permittivity of Water-in-LiTFSI are compared against experimental measurements~\cite{kim2021dynamic} in Figure~\ref{fig:DIE}. Experimentally, we observe a decaying profile from the pure water state of $\epsilon_r\sim80$ to $\epsilon_r\sim15$ in the super-concentrated solution at 21 m~\cite{kim2021dynamic}. The mean-field associating site thermodynamics with cluster effective medium framework's predictions quantitatively capture these experimental measurements.

\subsection{Molecular Diffusivity}
The formation of water rich domains promoting ionic transport has been observed in Water-in-LiTFSI~\cite{borodin2017liquid}. Therefore, we will again employ the Hashin \& Shtrikman upper bound (H-S) and Bruggeman (B) effective medium theories. Here, we consider the solvent as the connected highly diffusive region to calculate the effective vehicular diffusivity~\cite{hashin_variational_1962,hashin_variational_1962-1,bruggeman1935berechnung}.
\begin{equation}
    \label{V_Diff}
    \bar{D}_{i|0} = \begin{cases} 
        D_i^\circ\frac{2\varphi_s}{3-\varphi_s} & , \text{ H-S} \\
        D_i^\circ \varphi_s^{3/2}& , \text{ B} \\
   \end{cases}
\end{equation}
\noindent where, $D_i^\circ$ is the dilute diffusivity of species $i$ and $\varphi_s$ is the volume fraction of solvent.

To determine the effective structural diffusivity, the ionic species and solvent must be treated differently given coupled-fluxes. For the cations and anions, the $\bar{D}_{i|1}$ can be considered as a constant, $D_i^{hop}$, determined by the super-concentrated diffusivity measurement. For the solvent experiencing strong coupled-fluxes from cation (+) drag, one needs to account for this coupled motion, i.e. $\bar{D}_{s|1} = D_s^{hop} + \mathcal{D}^{eff}_+$.

\begin{figure}[h!]
     \centering
     \includegraphics[width= .95\textwidth]{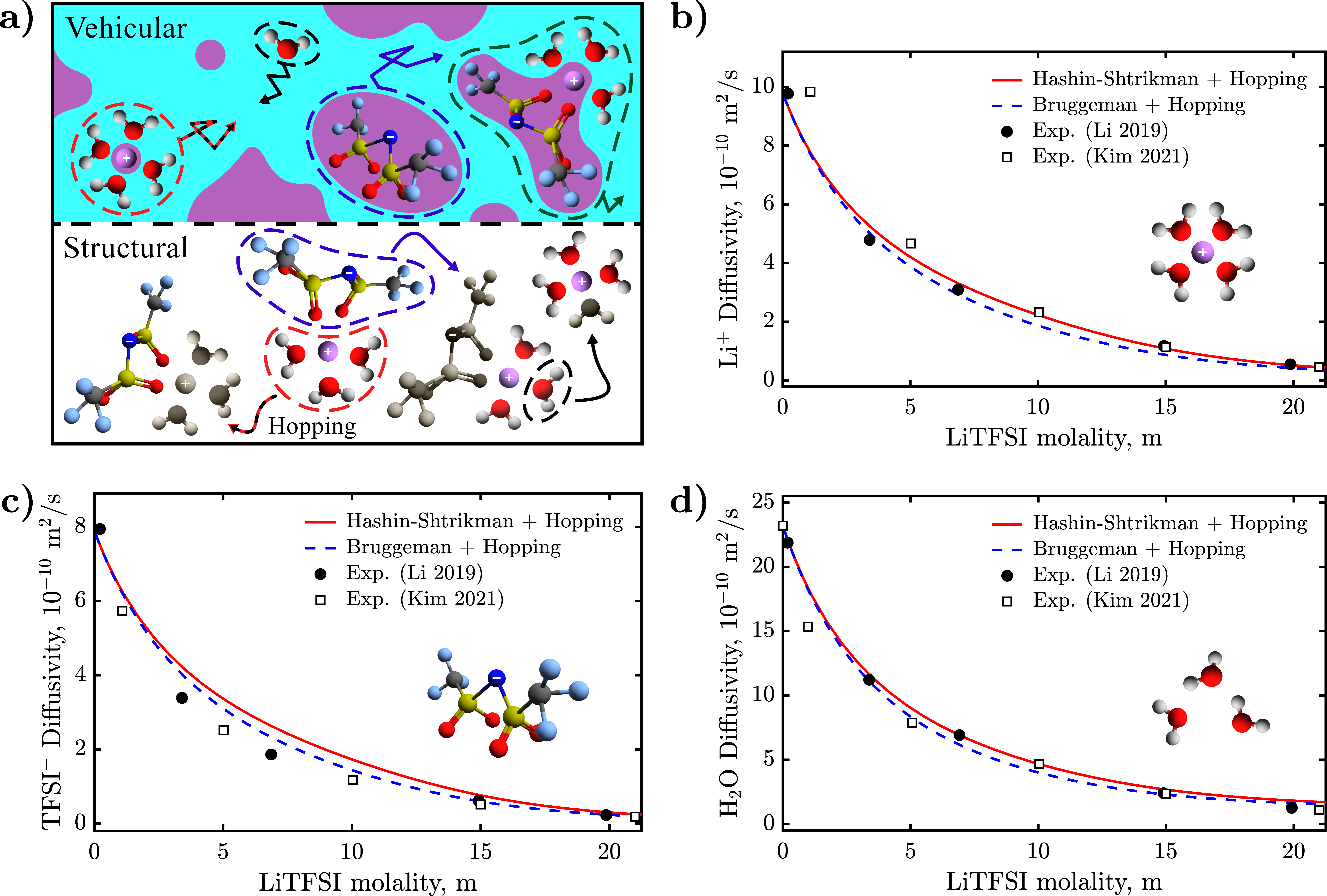}
     \caption{Molecular diffusivity of Water-in-LiTFSI. (a) A schematic of the microscopic contributions to the molecular diffusivity of Water-in-LiTFSI: the vehicular section highlights the motion of clusters as randomly walkers and the structural section highlights the motion from the fluctuations of the clusters breaking apart and individual elements moving before re-associating. (b-d) The MFAST-CEM framework's predictions with the Hashin \& Shtrikman upper bound and Bruggeman approaches with hopping for the molecular diffusivity of  Li$^+$, TFSI$^-$, and H$_2$O, respectively, ranging from the dilute to super-concentrated regimes compared against experimental data~\cite{li2019transport,kim2021dynamic}. The framework is applied at 25$^\circ$C in line with the experimental measurements and parameterized as follows: $D_+^\circ=9.8\times10^{-10}$ m$^2$/s, $D_-^\circ=7.9\times10^{-10}$ m$^2$/s, $D_+^\bullet=5.5\times10^{-11}$ m$^2$/s, and $D_-^\bullet=2.3\times10^{-11}$ m$^2$/s from \cite{li2019transport}; $D_s^\circ=23.2\times10^{-10}$ m$^2$/s and $D_s^\bullet=11.0\times10^{-11}$ m$^2$/s from \cite{kim2021dynamic}; $f_+=4$, $f_-=3$, $f_s=1$, and $\Delta g_+ = 6.46$ kJ/mol from \cite{mceldrew2021ion}; with molecular volumes $v_s$ = 20.18 \AA$^3$, $v_-$ = 162.81 \AA$^3$ using MoloVol~\cite{maglic2022molovol} and the ionic radius $v_+$ = 1.84 \AA$^3$.}
     \label{fig:Diff}
\end{figure}

The MFAST-CEM's predicted molecular diffusivities for Water-in-LiTFSI are compared against experimental measurements in Figure~\ref{fig:Diff}~\cite{li2019transport,kim2021dynamic}. A sample schematic of the diffusive environment is displayed in Figure~\ref{fig:Diff}.a). Here, the free species can easily diffuse and the ones with ionic associations only slightly contribute; however for water, it experiences coupled motion from the Li$^+$ due to their strong association. The MFAST-CEM's predicted diffusivity for Li$^+$, TFSI$^-$, and H$_2$O are respectively shown in Figure~\ref{fig:Diff}.b-d). In all these cases, the MFAST-CEM framework employed quantitatively captures the decaying diffusivity profiles observed experimentally~\cite{li2019transport,kim2021dynamic}. As seen by MFAST-CEM's ability to capture the H$_2$O's diffusivity profile, the coupled-fluxes commonly found in these concentrated solutions may be directly accounted for through the CEM perspective.

\newpage

\section{Discussion}

Through careful accounting of the molecular-level interactions that lead to microscopic and macroscopic structuring, we design a theory able to capture critical properties in concentrated solutions such as the dielectric constant, diffusivity, electrical conductivity, thermal conductivity, and magnetic permeability. While we only demonstrate it here for concentrated electrolytes' dielectric permittivity and molecular diffusivity, the CEM theory is expected to be amendable to other macroscopic properties previously mentioned. Moreover given that the theory is designed around the assumption that each type of cluster occupies a given volume fraction with a particular “pure phase” physical property, one may be able to construct analogous cluster effective medium theories for other concentrated solutions such as: polymer solutions and melts, nanoemulsions, colloidal aggregation/gelation, biomolecular condensates, and setting of cement paste. Note while we employed simple decomposition of the properties and regions for the concentrated electrolytes, one could incorporate additional terms and local cluster identities into the theory to incorporate additional physics into the CEM models. However, accounting for these additional “pure phases” naturally requires additional parameterization, thus, creating a tradeoff between having an accessible parameterization theory and higher resolution predictions. The current MFAST-CEM framework tackles compositional variations. Incorporating a temperature dependent expression for the Gibbs free energy of short-range associations and the “pure phase” properties could allow one to capture both the compositional and thermal variations of the macroscopic properties. Additionally, one could implement a self-consistent field theory for these “pure phase” properties. Lastly, directly evaluating the microstates' diffusivities using molecular dynamics simulations could provide keen insight into a uniquely accounting for the characteristic microstate diffusivities.

Using classical continuum effective medium theory to average the “pure phase” properties on molecular domains, cluster effective medium theory quantitatively captures macroscopic properties for concentrated electrolytes. This finding is surprising given the foundations of continuum effective medium theories. Furthermore, this result suggests the potential existence of these “pure phase” properties for molecular clusters. The result additionally highlights the need for future investigations to answer the following gaps: characterization of the limitations of CEM's postulate of “pure phase” properties, how these limitations interplay with the microstructures, and the role of the continuum effective medium theory used. Similarly, CEM's “pure phase” properties are currently determined from experiments; but, incorporating a microscopic theory to capture these variations from the individual microstates dynamic response could further expand its applicability. This perspective is highlighted in the companion manuscript~\cite{Compan_PRE}.

There are many important properties that do not satisfy a “gradient-driven flux law” such as ionic conductivity, thermal diffusivity, dielectric loss, transference number, viscosity, and species activity. However, these properties are strongly connected to the macroscopic properties that our theory can predict. Therefore leveraging the perspective proposed here, one might be able to extend these models to predict these critical macroscopic properties such as the ionic conductivity and viscosity.

\section{Conclusion}

In this Letter, we propose how molecular-level interactions may give rise to the compositional variations of the macroscopic properties in concentrated solutions, such as concentrated electrolytes. Our CEM theory is constructed by accounting for how the distribution of local short-range structures, their “pure phase” physical properties, and structural inhomogeneities are averaged to create the observable macroscopic properties. Thereby, we develop a natural extension of continuum effective medium theory to a molecular-level. Applying this MFAST-CEM framework to Water-in-LiTFSI with experimentally determined parameters, allows for the quantitative prediction of the dielectric permittivity and molecular diffusivity over a wide range of concentrations. In the future, extending this perspective could enable predictions of critical properties such as ionic conductivity or viscosity, that do not follow a “gradient-driven flux law”, but are highly connected to properties that do follow these laws, such as the dielectric permittivity or molecular diffusivity.

\section{Acknowledgements}
D.M.M. \& M.Z.B. acknowledge support from the Center for Enhanced Nanofluidic Transport 2 (CENT$^{2}$), an Energy Frontier Research Center funded by the U.S. Department of Energy (DOE), Office of Science, Basic Energy Sciences (BES), under award \# DE-SC0019112. D.M.M. also acknowledges support from the National Science Foundation Graduate Research Fellowship under Grant No. 2141064. D.A.S. and B.M.G acknowledge support from the National Science Foundation under award number 2045868.

\newpage

\renewcommand{\figurename}{Figure}
\renewcommand{\theequation}{S\arabic{equation}} 
\renewcommand{\thefigure}{S\arabic{figure}} 
\renewcommand{\thetable}{S\arabic{table}}  

\setcounter{equation}{0}
\setcounter{figure}{0}
\setcounter{table}{0}
\setcounter{section}{0}

\begin{center}
    \section*{Supplemental Information}
\end{center}

\section{Mean-Field Associating Site Thermodynamics (MFAST) Theory} 

In order to utilize the cluster effective medium (CEM) theory, an equilibrium distribution of molecular cluster or nanoscale domains must be known. Quantifying this distribution can be done with molecular dynamics (MD) simulations, advanced experimental imaging, or statistical mechanical theory from pair-wise association free energies~\cite{seo2012electrolyte,mceldrew2021ion,efaw2023localized,ebata1998vibrational,seo2012electrolyte,borodin2017liquid,efaw2023localized,lai2025linking,muller2001molecular,mceldrew2020theory}. In this work, we determined the equilibrium distribution through the mean-field associating site thermodynamics (MFAST) theory producing the MFAST-CEM framework.

Short-range associations create local ordering and give rise to a rich set of microscopic environments. In concentrated electrolytes, this heterogeneity has been previously explored with mean-field cluster distribution theories to understand the thermodynamic bulk properties and behavior in the electrical double layer~\cite{mceldrew2020theory,mceldrew2021correlated,mceldrew2021ion,McEldrewsalt2021,goodwin2022gelation,goodwin2023theory,markiewitz2024electric,markiewitz2025ionic,goodwin2025theory}. Here, we seek to characterize the local solvation environment of the species. Therefore, the microstates will be defined as the local coordination environment and the likelihoods can be written as $\mathcal{P}_i(\{n_j\})$ where $\{n_j\}$ enumerates each species associated to species $i$. This simplification allows a reduction in complexity and an increase in robustness for its application. The added robustness allows the theory to be applied to systems with multiple salts and even solvents that can form multiple associations. Here, consider an electrolyte with cations (+), anions (-), and solvent ($s$) where the solvent-anion associations are negligible. This kind of concentrated electrolyte is commonly refereed to as a solvent-in-salt electrolyte (SiSE). One can consider each species $i$ to have some likelihood of being associated to another species $j$, which represents the association probability ($p_{ij}$). Now we can assert each species can form up to $f_i$ associations with other species, and these associations are site-independent. The functionality, $f_i$ can be determined by MD, chemical intuition, or existing experimental techniques. From the site-independence, the distribution of local solvation environments, $\mathcal{P}_i(\{n_j\})$, is a multinomial distribution for the cations and a binomial distribution for the anions and solvent:
\begin{equation}
    \label{PC_LMD}
    \mathcal{P}_{+}(n_-,n_s) = \frac{f_+!}{n_-!n_s!\left(f_+-n_--n_s\right)!}p_{+-}^{n_-}p_{+s}^{n_s}\left(1-p_{+-}-p_{+s}\right)^{f_+-n_--n_s}
\end{equation}
\begin{equation}
    \label{A_LMD}
    \mathcal{P}_{-}(n_+) = \frac{f_-!}{n_+!\left(f_--n_+\right)!}p_{-+}^{n_+}\left(1-p_{-+}\right)^{f_--n_+}
\end{equation}
\begin{equation}
    \label{S_LMD}
    \mathcal{P}_{s}(n_+) = \frac{f_s!}{n_+!\left(f_s-n_+\right)!}p_{s+}^{n_+}\left(1-p_{s+}\right)^{f_s-n_+}
\end{equation}

\noindent Overall from these likelihoods of a species $i$ to be in microstate $k$, $\mathcal{P}_{i}(k)$, one can calculate the concentrations of these microstates: $c_{i|k} = c_i\mathcal{P}_{i}(k)$. Thus, the concentration of bare species can be written as $c_{i|bare}=c_i\left(1-\sum_jp_{ij}\right)^{f_i}$. 

Formulating CEM theory in the simplest fashion requires identifying the essential microstates. For example, a cation that is surrounded by only $f_+$ solvents compared to one surrounded by only $f_+-1$ solvents would likely behave differently; however, this difference could be marginal compared to the cation's behavior when it is associated to an anion. Therefore when constructing the simplest version of CEM theory, one should classify microstates by the ones that have identifiable different effects to the species properties. This treatment allows one to use cluster effective medium theory will avoiding excessive experimental or simulation parameterization. The concentration of free states can be defined as local solvation environments without associations that strongly effect the species properties. Here the inhibiting associations appear to be ionic associations; hence, the microstates can be defined by the number of ionic associations present, $\mathcal{P}_{i}(n_{\pm})$, where $n_{\pm}$ representatives the number of ions in the local solvation environment. Now, one can define the free species as $c_{i|free}=c_i\mathcal{P}_{i}(0)$. Similarly, one can define species with one ionic association as $c_{i|assoc,1}=c_i\mathcal{P}_{i}(1)$. One can perform similar calculations for species with two ionic associations and other classification of local coordination based microstates. In general, specific microstates $\mathcal{P}_{i}(k)$ can be obtained through combinatorics using the association probabilities and functionalities.

The number of associations present is a conserved quantity that provides a set of conservation equations: for cation-anion associations,
\begin{equation}
    \label{CA_CoA}
    f_+c_+p_{+-} = f_-c_-p_{-+} = c_{+-}
\end{equation}

\noindent and for cation-solvent associations,
\begin{equation}
    \label{CS_CoA}
    f_+c_+p_{+s} = f_sc_sp_{s+} = c_{+s}
\end{equation}

\noindent Here, $c_{ij}$ is the concentration of $ij$ associations. Building on this perspective of sites and associations, one can construct a set of mass action laws around the associated and unassociated sites. For cation-anion associations,
\begin{equation}
    \label{CA_MAL}
    K_{+-} = \exp\left(-\frac{\Delta g_{+-}}{k_BT}\right)= \Gamma_{+-} \frac{c_{+-}}{c_{+\o}c_{-\o}}
\end{equation}

\noindent and for cation-solvent associations,
\begin{equation}
    \label{CS_MAL}
    K_{+s} = \exp\left(-\frac{\Delta g_{+s}}{k_BT}\right)= \Gamma_{+s} \frac{c_{+s}}{c_{+\o}c_{s\o}}
\end{equation}

\noindent Here, $K_{ij}$ is the equilibrium constant, $\Delta g_{ij}$ is the Gibbs free energy of forming a short-range association, $\Gamma_{ij}$ is the quotient of activity coefficients, and $c_{i\o}$ is the concentration of open sites of species $i$ ($c_{i\o}=f_ic_i\left(1-\sum_kp_{ik}\right)$). This formulation highlights how the local solvation environment can be thermodynamically governed by these short-range associations. In previous cluster theories, an equivalent to $\Gamma_{ij}$ was set as the inverse volume of one of the species ($v_i^{-1}$) for all $\Gamma_{ij}$, such as the solvent or cation volume~\cite{mceldrew2020theory,mceldrew2021ion,McEldrewsalt2021,goodwin2023theory,markiewitz2024electric,markiewitz2025ionic,goodwin2025theory}. Additionally, previous cluster theories worked with concentrations derived from the incompressibility approximation, see Section~\ref{IA}.

In this work, we assert that the quotient of activity coefficients is equal: $\Gamma_{+-}=\Gamma_{+s}$. Additionally for simplicity, we assert that the cations always have a full solvation shell: $p_{+-}+p_{+s}=1$. This approximation, commonly called the sticky cation approximation, has been shown to typically be a reasonable approximation~\cite{mceldrew2021ion}. Additionally, the sticky cation approximation introduces a singularity in the mass action laws that can be removed by dividing Eqn.~\eqref{CA_MAL} by Eqn.~\eqref{CS_MAL} resulting in,
\begin{equation}
    \label{S_MAL}
    K_+=\frac{K_{+-}}{K_{+s}} = \frac{p_{-+}\left(1-p_{s+}\right)}{p_{s+}\left(1-p_{-+}\right)}.
\end{equation}

Through solving Eqns.~\eqref{CA_CoA}-\eqref{CS_CoA} with Eqn.~\eqref{S_MAL}, $\Gamma_{+-}=\Gamma_{+s}$, and $p_{+-}+p_{+s}=1$, one can obtain the association probabilities and in turn the various microstates at a given concentration given the Gibbs free energy of cation association, $\Delta g_+ = \Delta g_{+-} - \Delta g_{+s} = -k_BT\ln{K_+}$. It is important to note that the individual Gibbs free energy of association can depend on the reference state of the system, i.e. the quotient of activity coefficient selected as well as the concentration formalism used. For example when using the sticky cation approximation with equal quotients of the activity coefficients, the Gibbs free energy of cation association will be independent of the derivation of the concentration for the system. For example if converting to concentration from molality using a constant density approximation, the real concentration will differ from this effective concentration. This difference will result in the individual Gibbs free energy of association extracted from molecular dynamics simulations varying based on the reference state, as well as the exact formulation employed. For the applications shown here, the difference between working with constant density concentration obtained through the molality and the physical concentration is not expected to play a significant role so long as the MFAST-CEM framework is consistently employed. The reason for this effect is the cancellation of terms leading to the solvent-salt mole ratio ($r_{s}=c_{solvent}/c_{salt}$) governing the application of MFAST and CEM in the case of the sticky cation approximation with $\Gamma_{+-}=\Gamma_{+s}$. Hence, as the constant density approximation does not change $r_s$ the effects observed are insignificant for the molecular diffusivity and dielectric permittivity. The exception to this result is discussed in Section~\ref{IA}.

In the case of SiSEs considered here under the sticky cation approximation, the association probabilities can be solved for explicitly as a function of $K_+=\exp(-\Delta g_+/k_BT)$, the functionalities ($f_i$), and the solvent-salt mole ratio ($r_{s}=c_{solvent}/c_{salt}$), by first solving for $p_{+-}$:
\begin{equation}
    \label{Analytic_Prob_ppm}
    p_{+-} = \frac{f_sr_s-f_++K_+\left(f_++f_-\right)-\sqrt{\left(K_+\left(f_--f_+\right)+f_sr_s+f_+\right)^2+4\left(K_+-1\right)f_+f_sr_s}}{2\left(K_+-1\right)f_+}
\end{equation}

\noindent By invoking the sticky cation approximation, one can calculate $p_{+s}=1-p_{+-}$. Additionally through the conservation of associations, we can obtain $p_{-+}=f_+p_{+-}/f_-$ and $p_{s+} = f_+p_{+s}/f_sr_s$.

\subsection{Incompressibility / Constant Density Approximation}~\label{IA}

In previous concentrated electrolyte cluster theories, incompressibility was a necessary assumption to extract the full cluster distribution functions~\cite{mceldrew2020theory,mceldrew2021correlated,mceldrew2021ion,McEldrewsalt2021,goodwin2022gelation,goodwin2023theory,markiewitz2024electric,markiewitz2025ionic,goodwin2025theory}. However, incompressibility is also useful for initial calculations when converting between molarity (M) and molality (m). Under incompressibility,
\begin{equation}
    \sum_i\varphi_i = 1
\end{equation}

\noindent where $\varphi_i = C_i^*v_i$ is the volume fraction of the $i^{th}$ species, $C_i^*$ is the effective number density, and $v_i$ is the volume of an individual molecule of species $i$. For simplicity, consider a water-in-salt electrolyte, where $\varphi_++\varphi_-+\varphi_s=1$ and the volume of an individual water molecule is used as the reference site volume. Here from bulk electronuetrality, the volume fractions are also constrained as $\varphi_+/v_+=\varphi_-/v_-$. From the incompressibility constraint, rough calculations of the concentration and volume fractions are accessible from the molality ($m$) and the solvent-salt mole ratio ($r_s$). For a given molality,
\begin{equation}
    \varphi_+ = \left(1+\left(\frac{v_s}{mM_{s}}+v_-\right)\frac{1}{v_+}\right)^{-1}
\end{equation}

\noindent where $M_{s}$ is the molar mass of the solvent. For a given solvent-salt mole ratio, $r_s$,
\begin{equation}
    \varphi_+ = \frac{v_+}{v_sr_s+v_++v_-}
\end{equation}

Note that typically these cluster theories assert that the volume of each species stays constant with changing concentrations. While this approximation is naive as it neglects the variations in the solution's density with concentrations, we will employ incompressibility for our calculations reported here. This simplification removes the need to calculate the effective species' volumes at specific concentrations, thereby, allowing an idealized volume to be used. Additionally, we can also convert between the molarity (M) and molality under the constant density approximation,
\begin{equation}
    m = \frac{v_s}{M_{s}}\left(\frac{10^{-3}}{N_A\text{M}}-v_+-v_-\right)^{-1}
\end{equation}

\noindent where $N_A$ is Avogadro's constant. One can also directly define other useful quantities, like the volume fraction of ions:
\begin{equation}
    \varphi_{ions} = \varphi_+\left(1+\frac{v_-}{v_+}\right) = 1-\varphi_s
\end{equation}

Of course, the incompressibility assumption is not necessary to use the theories presented here. Measuring the concentration in molarity directly allows for its application. Therefore, additional investigation could further improve the current theory. Note that as the CEM theory requires the volume fractions some mapping must be used to convert from the concentrations into the volume fraction of the system. However, the equilibrium distribution of the microstates from MFAST with the sticky cation case is independent of the application of the constant density approximation. Given that CEM is a function of the volume fractions, if the species volumes ($v_i$) do not scale proportionately to one another, then variations in the MAST-CEM predictions can be observed even when using the sticky cation approximation with $\Gamma_{+-}=\Gamma_{+s}$. In this case, one would need an explicit mapping of how the individual molecular volumes change with concentration. A case where this could occur is with larger polymer-like species where based on the solutions concentration and composition the species will take up more or less space depending on the solution.

\subsection{Statistical Theory of Short-Range Associations Predictions}

The mean-field associating site thermodynamics (MFAST) theory is able on its own to provide keen insights into the local structuring and microscopic distributions of species in these concentrated electrolytes. Here, we will demonstrate some of its predictions and their variations with molality such as the association probabilities, distribution of microstates, and volume fractions for Water-in-LiTFSI. For these predictions, we will be using the parameters shown in Table~\ref{tab:SI_Param_1}.

\begin{table}
\caption{Water-in-LiTFSI equilibrium distribution parameterized for the mean-field associating site thermodynamics (MFAST) theory's predictions. The $\Delta g_{+}$ value was calculated from MD simulations at 26.85$^\circ$C~\cite{mceldrew2021ion}.}
\label{tab:SI_Param_1}
\centering
\begin{tblr}{
  cell{1}{1-4} = {c},
  cell{2}{1-4} = {c},
  cell{2}{2} = {c=2}{},
  cell{3}{1-4} = {c},
  cell{4}{1-4} = {c},
  cell{5}{1-4} = {c},
  cell{3}{4} = {r=3}{},
  vline{2-8} = {1}{},
  vline{-} = {2-10}{},
  hline{1} = {2-7}{},
  hline{2-10} = {-}{},
}
     & $v_i$ (\AA$^3$) & $f_i$~\cite{mceldrew2021ion} & $\Delta g_{+}$ (kJ/mol)~\cite{mceldrew2021ion}\\
\textbf{Water-in-LiTFSI} &  &  &  6.46 \\
Li$^+$ &  1.84 & 4 &  \\
TFSI$^-$ & 162.81~\cite{maglic2022molovol} & 3 &  \\
Water & 20.18~\cite{maglic2022molovol} & 1 & 
\end{tblr}
\end{table}

\subsubsection{Association Probabilities Predictions}
\begin{figure}[h!]
     \centering
     \includegraphics[width= .75\textwidth]{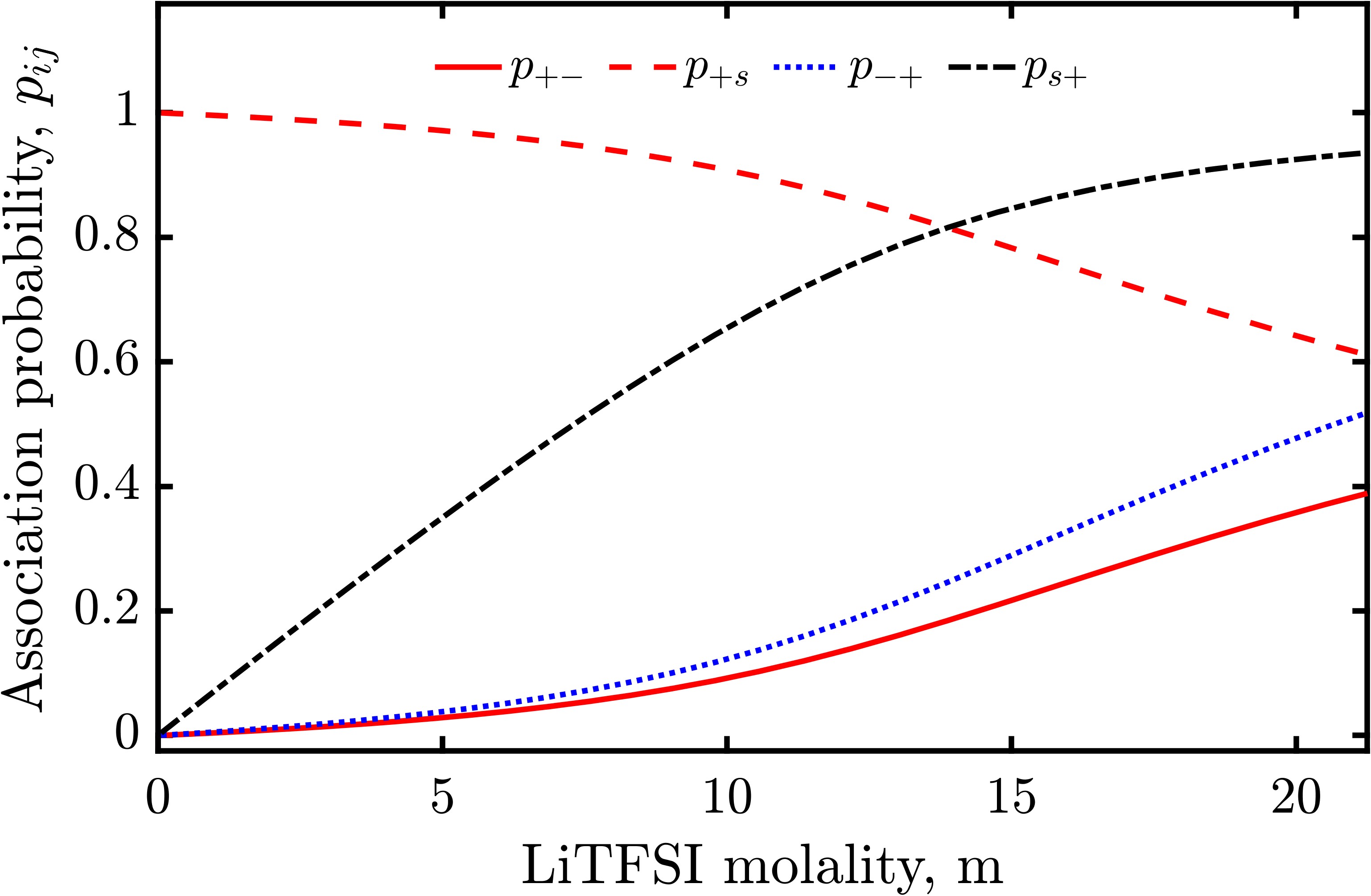}
     \caption{Association probability for Water-in-LiTFSI. The predicted association probabilities changing with molality from the statistical theory of short-range associations is shown. The theory is parameterized as shown in Table~\ref{tab:SI_Param_1} and modeled at 25$^\circ$C.}
     \label{fig:Prob}
\end{figure}

The association probabilities and their variation with molality are shown in Figure~\ref{fig:Prob}. Predicting the association probabilities provide crucial insights into the local structuring of individual species allowing classification of different microstates for a species. These states are typically associated or free; but in the case of ion hopping, classifying species that only have one ionic association is important as those microstates are the leading-order species contributing to structural diffusion. In Figure~\ref{fig:Prob}, we can observe the likelihood of a cation forming a cation-anion association slowly increasing with molality; and, a similar but slightly quicker trend in the likelihood of an anion forming an anion-cation association. Additionally with increasing molality, the likelihood of a solvent forming a solvent-cation association begins to quickly and consistently grow before saturating in the highly concentrated regime. Inversely, we observe the likelihood of a cation forming a cation-solvent association decreasing gradually before accelerating its decay in the highly concentrated regime. This effect emerges due to more anions being present, thus, increasing competition between anions and solvents for a cation association.

\subsubsection{Equilibrium Distribution of Microstates}

\begin{figure}[h!]
     \centering
     \includegraphics[width= .95\textwidth]{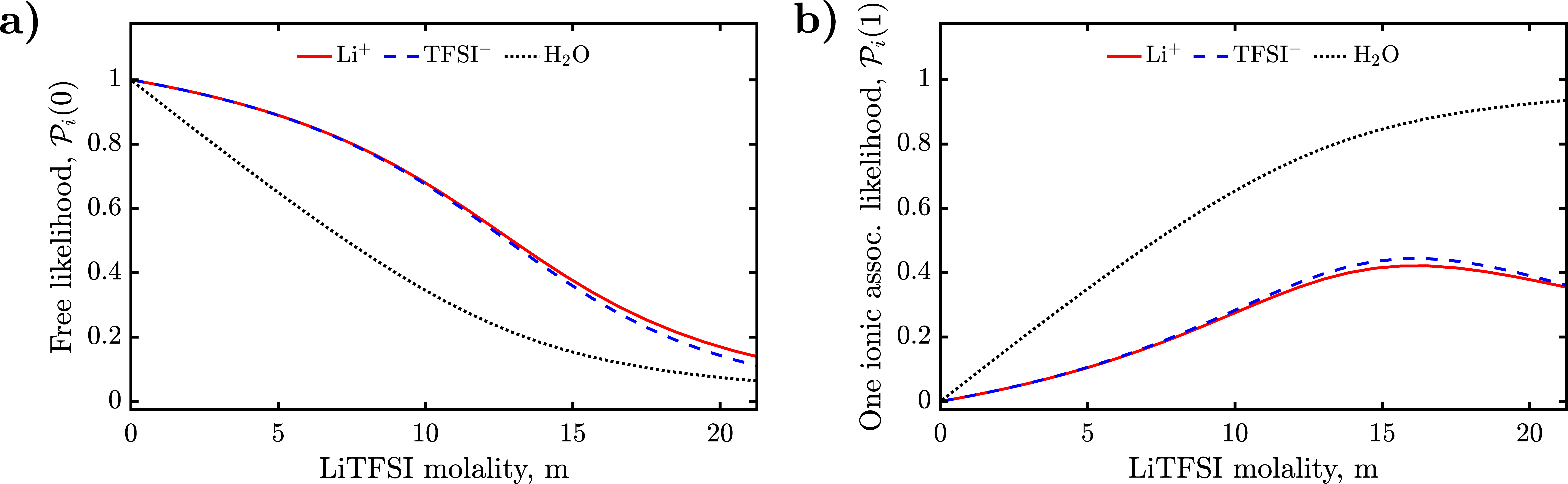}
     \caption{Equilibrium distribution of essential microstates for Water-in-LiTFSI. (a) The species free likelihood, $\mathcal{P}_i(0)$, is shown over a range of molalities. (b) The variations in the likelihood of a species to have only one ionic association, $\mathcal{P}_i(1)$, with molality is displayed. The theory is parameterized as shown in Table~\ref{tab:SI_Param_1} and modeled at 25$^\circ$C.}
     \label{fig:microstates}
\end{figure}

The association probabilities can be used to calculate the likelihood of free species, $\mathcal{P}_i(0)$, and species with only one ionic association, $\mathcal{P}_i(1)$, change with the molality as shown in Figure~\ref{fig:microstates} for Water-in-LiTFSI. These likelihoods are essential to using our CEM theory and beyond MFAST can be directly extracted from MD simulations or advanced experimental imaging. Beyond the ones discussed here, other likelihoods of specific microstates can be calculated depending on the theory's needs. The species free likelihood is displayed in Figure~\ref{fig:microstates}.a). The likelihood of free water decays quickly with molality as a result of the Li$^+$ preferentially associating with the water. Furthermore around 15 m, the likelihood of free water begins to plateau as a result of the large concentration of TFSI$^-$ competing with water for Li$^+$'s associations. The likelihood of free Li$^+$ and TFSI$^-$ decays sigmoidally with similar values till around 12 m. At higher molalities, the likelihood of free TFSI$^-$ begins to decay quicker than the likelihood of free Li$^+$'s decay. This departure arises from the asymmetry between Li$^+$'s and TFSI$^-$'s functionalities, $f_+=4$ and $f_-=3$. 

Additionally, one can consider the likelihood of a species to have only one ionic association, i.e. $\mathcal{P}_i(1)$, for Water-in-LiTFSI as shown in Figure~\ref{fig:microstates}.b). Here, we see the likelihood of once ionic associated water to gradually increase before plateauing around 15 m. This trend aligns with 1-$\mathcal{P}_i(0)$ as, here, water assumes a functionality of one which means it can only be free or associated. However, the Li$^+$ and TFSI$^-$ have a functionality greater than one; therefore, they have multiple microstates available. For this reason, we observe bell-shaped profiles in the ion's $\mathcal{P}_i(1)$. Initially with more salt, more ionic associations will occur; but after a certain concentration, ions will form associations with multiple ions leading to the decay in $\mathcal{P}_\pm(1)$.

\subsubsection{Volume Fraction Predictions}
\begin{figure}[h!]
     \centering
     \includegraphics[width= .95\textwidth]{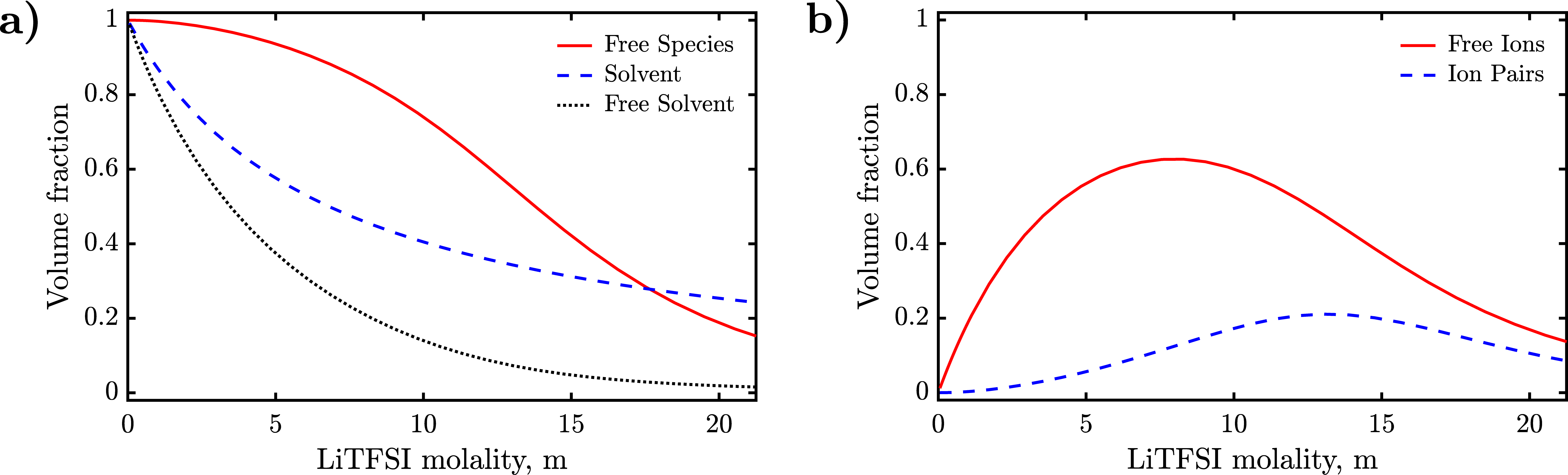}
     \caption{Key volume fractions in Water-in-LiTFSI using mean-field associating site thermodynamics (MFAST) theory. (a) Shows how the volume fraction of free species, solvent, and free solvent changes with the molality. (b) Demonstrates how the volume fraction of free ions and ion pairs changes with molality. The theory is parameterized as shown in Table~\ref{tab:SI_Param_1} and modeled at 25$^\circ$C.}
     \label{fig:vol_frac}
\end{figure}

The mean-field associating site thermodynamics (MFAST) theory can predict the various volume fractions of microstates, another critical quantity, as shown in Figure~\ref{fig:vol_frac}. These classifications can form the mathematical basis for identifying the key regions for implementing CEM theory. The free species, solvent, and free solvent volume fractions are shown in Figure~\ref{fig:vol_frac}.a). The free volume fraction displays sigmoidal decay beginning gradually before accelerating around 14 m for Water-in-LiTFSI. Meanwhile, the solvent and free solvent volume fractions initially decay quickly before transitioning to a slower decay in the highly concentrated regime. To develop the molecular diffusivity version of our CEM theory, we utilize the solvent volume fraction to identify the mobile and immobile transport regions. In order to develop the dielectric permittivity version of our CEM theory, we consider the highly conducting phase as free solvent molecules and the insulating phase as the associated solvent molecules and salt species. The free ionic species and ion pair volume fractions from MFAST are shown in Figure~\ref{fig:vol_frac}.b). These fractions are important as they represent the volume fraction of species able to vehicularly diffuse compared to structurally diffuse. Here, we observe the free ions volume fractions peak around 7.6 m and the ion pairs peak later at 13 m.

\section{Experimental Protocol and Literature Collection}
In this work, we demonstrate the mean-field associating site thermodynamics with cluster effective medium (MFAST-CEM) framework for the molecular diffusivity and dielectric permittivity of Water-in-LiTFSI. Accomplishing this task required (1) experimental and molecular dynamics (MD) simulations, to parameterize the MFAST-CEM framework, and (2) experimental measurements to compare with the MFAST-CEM's predictions. The CEM theory requires parameterization by specific macroscopic measurements such as the dilute molecular diffusivity coefficients and the super-concentrated molecular diffusivity coefficients, which can be directly experimentally measured. Additionally, the MFAST-CEM framework needs molecular properties such as the effective species volumes and functionalities that can be obtained from experiments, chemical structures, or MD simulations. For the Water-in-LiTFSI, these properties were previously reported from MD simulations conducted at 300K~\cite{mceldrew2021ion}. Here, the effective species volumes are extracted from MoloVol and the ionic radius is used for Li$^+$~\cite{maglic2022molovol}. The last critical parameter needed is the Gibbs free energy of cation association ($\Delta g_+$), which is currently determined by MD simulations and has been previously reported for Water-in-LiTFSI at 300K~\cite{mceldrew2021ion}. The MFAST-CEM predictions of the macroscopic properties are compared against previously reported experimental measurements~\cite{li2019transport,kim2021dynamic}.

\subsection{Literature Data}
The remaining parameters for the MFAST-CEM frameworks are obtained from prior literature. These measurements are extracted from the published plots via a digitizer~\cite{li2019transport,kim2021dynamic}. For the dielectric permittivity of Water-in-LiTFSI, the reported dielectric permittivity values reported in a table differed from the reported fitted parameters obtained with the dielectric relaxation spectroscopy measurements~\cite{kim2021dynamic}. In this case for all but the pure water measurement, we directly calculate the static dielectric permittivity values from their reported fitting equation and parameters.

\bibliography{CEM.bib}

\end{document}